\documentclass[aps,prb,twocolumn,showpacs,superscriptaddress]{revtex4-2}

\usepackage{graphicx}
\usepackage{dcolumn}   
\usepackage{bm}        
\usepackage{amssymb}   
\usepackage{amsmath}
\usepackage{url}
\usepackage{layout}
\usepackage{color}
\usepackage{colortbl}
\usepackage{epsfig}
\usepackage{tabularx}
\usepackage{mathrsfs}

\usepackage{appendix}
\usepackage{xcolor}
\usepackage[thinlines]{easytable}
\usepackage{makecell}
\usepackage{tikz,pgf}
\usepackage{booktabs}
\usepackage{float}
\usepackage{hyperref}
\hypersetup{colorlinks,citecolor=blue}

\begin{document}
\title{Proximity-induced superconductivity in the thin-film hybrid nickelate La$_7$Ni$_5$O$_{17}$}

\author{Cui-Qun Chen}
\thanks{These two authors contributed equally to this work.}
\affiliation{Guangdong Provincial Key Laboratory of Magnetoelectric Physics and Devices, State Key Laboratory of Optoelectronic Materials and Technologies, Institute of Neutron Science and Technology, School of Physics, Sun Yat-sen University, Guangzhou 510275, China}

\author{Ming Zhang}
\thanks{These two authors contributed equally to this work.}
\affiliation{Zhejiang Key Laboratory of Quantum State Control and Optical Field Manipulation,
Department of Physics, Zhejiang Sci-Tech University, 310018 Hangzhou, China}

\author{Fan Yang}
\email{yangfan\_blg@bit.edu.cn}
\affiliation{School of Physics, Beijing Institute of Technology, Beijing 100081, China}

\author{Dao-Xin Yao}
\email{yaodaox@mail.sysu.edu.cn}
\affiliation{Guangdong Provincial Key Laboratory of Magnetoelectric Physics and Devices, State Key Laboratory of Optoelectronic Materials and Technologies, Institute of Neutron Science and Technology, School of Physics, Sun Yat-sen University, Guangzhou 510275, China}

\begin{abstract}
The discovery of superconductivity in hybrid Ruddlesden--Popper (RP) nickelates provides a route to disentangling the roles of layer sequence, charge transfer, and interlayer coupling in unconventional superconductivity. Here, we investigate the electronic structure and pairing mechanism of thin-film La$_7$Ni$_5$O$_{17}$, a bilayer-trilayer (2323) hybrid RP nickelate, using density-functional theory (DFT) calculations and random-phase approximation (RPA). The DFT-calculated band structure can be separated into two weakly coupled sets of sub-bands derived from the bilayer and trilayer subsystems. The bilayer-derived $\gamma^{\rm II}$ band crosses the Fermi energy, whereas the trilayer-derived one remains below it. The resulting Fermi surface contains seven pockets, including three predominantly from the bilayer subsystem and four from trilayer subsystem. Ten-orbital model reveals an intersubsystem charge transfer of approximately 0.1 electrons from the bilayer to the trilayer subsystem, leaving the bilayer subsystem hole-doped. RPA calculation yields a bilayer-dominated $s^{\pm}$ pairing symmetry, while the trilayer subsystem acquires a finite superconducting gap through proximity-like induced pairing response but does not support a comparable intrinsic pairing instability. Our results identify the bilayer subsystem as the primary source of pairing in the 2323 phase, while the metallic trilayer subsystem modifies the superconducting state through charge redistribution and proximity-induced superconductivity. 

\end{abstract}
\maketitle

\section{Introduction}
 
The discovery of high-temperature superconductivity (SC) in pressurized La$_3$Ni$_2$O$_7$ has established Ruddlesden--Popper (RP) nickelates as a promising platform for unconventional SC~\cite{bilayernature,NPzhang,Hou_2023}. SC has subsequently been reported in trilayer La$_4$Ni$_3$O$_{10}$ under pressure and in bilayer nickelate films at ambient pressure~\cite{zhu_superconductivity_2024,zhang2025superconductivity,ko_signatures_2025,zhou_ambient-pressure_2025}. These experimental observations have stimulated extensive theoretical and experimental
studies~\cite{bilayermodel,YangF2023,PhysRevLett.134.076001,WangQH2023,PhysRevB.109.L220506,luo2024high,wu2024superexchange,  cpl_41_7_077402,shilenko2023correlated,yang2023interlayer,PhysRevLett.131.206501,kaneko2024pair,heier2024competing,zhang2024strong,lu2024interlayer,qu2024bilayer,yang2024strong,jiang2024pressure,chen2025charge,shao2024possiblehightemperaturesuperconductivitydriven,PhysRevB.110.014503,chen_electronic_2026}. Some theoretical studies have proposed sign-changing $s^{\pm}$ states driven by spin fluctuation in bilayer and trilayer nickelates~\cite{WangQH2023,YangF2023,zhang2024structural,heier2024competing,sakakibara2024possible,PhysRevLett.134.076001,Gu_2025,PhysRevB.109.L220506,PhysRevB.110.L180501,tian2024correlation, PhysRevB.109.144511}. Other studies have emphasized the importance of interlayer superexchange and singlet formation in shaping the pairing tendency of pressurized La$_3$Ni$_2$O$_7$ \cite{
yang2023interlayer,qin2023high,oh2023type,shen2023effective,liao2023electron,kaneko2024pair,lu2024interplay,lu2024interlayer,qu2024bilayer,luo2024high,fan2024superconductivity,yang2024strong,zhang2024strong,jiang2024pressure,wu2024superexchange,Gu_2025,Pan_2024}.

Recently, hybrid RP nickelates have emerged as superconducting materials, providing a distinct platform for studying unconventional superconductivity. The 1212, 1313, and 2323 phases combine single-layer, bilayer, and trilayer subsystems in different sequences, thereby modifying their local electronic filling and interlayer coupling~\cite{shi2025superconductivityhybridruddlesdenpopperla5ni3o11,chen_jpcm, PhysRevB.110.L060510}. In the 1212 and 1313 phases, the single-layer subsystem is nearly insulating or Mott-like, whereas the bilayer or trilayer subsystem remains metallic~\cite{zhang_pairing_2026, Chen_2026,labollita2025correlated,PhysRevB.111.125111,PhysRevB.110.155145,PhysRevMaterials.8.074802}, consistent with ARPES measurements~\cite{nie_superconductivity_2026}. The low-energy carriers and leading intrinsic pairing instability therefore primarily reside in the metallic subsystem~\cite{zhang_pairing_2026,PhysRevB.110.155145,PhysRevB.111.125111,Chen_2026}. Moreover, theoretical studies suggest that the nearly insulating single-layer subsystem acts as a spacer between neighboring superconducting subsystems, forming an effective superconductor--normal metal--superconductor Josephson junction~\cite{zhang_pairing_2026,Chen_2026}. The resulting interlayer coupling can suppress the global $T_c$ relative to the corresponding pure RP nickelates. 

The 2323 phase La$_7$Ni$_5$O$_{17}$ presents a qualitatively different problem since both subsystems derive from metallic parent compounds, bilayer La$_3$Ni$_2$O$_7$ and trilayer La$_4$Ni$_3$O$_{10}$. Neither subsystem can therefore be excluded on the basis of insulating behavior. Consistent with this distinction, ARPES detects low-energy dispersions from both subsystems in thin-film La$_7$Ni$_5$O$_{17}$~\cite{nie_superconductivity_2026}. By contrast, a random phase approximation (RPA) study of the high-pressure phase identified a small trilayer-derived $\gamma_0$ pocket and an $s^{\pm}$ state originating from the trilayer subsystem, with a pairing strength comparable to that of bulk La$_3$Ni$_2$O$_7$~\cite{zhang2025magneticcorrelationspairingtendencies}. The absence of this pocket in thin-film ARPES raises the question of whether the experimentally realized structure has a different dominant scattering process and pairing instability. Therefore, it remains unclear which subsystem primarily drives SC in the thin-film La$_7$Ni$_5$O$_{17}$. 

In this work, we investigate the electronic structure and superconducting mechanism of thin-film La$_7$Ni$_5$O$_{17}$ by combining density-functional-theory calculations (DFT) and RPA. The calculated band structure can be separated into two weakly coupled sets of sub-bands from the bilayer and trilayer subsystems. The bilayer-derived $\gamma^{\rm II}$ band crosses the Fermi energy, whereas the corresponding trilayer-derived $\gamma^{\rm III}$ band remains below it, in agreement with the ARPES measurements~\cite{nie_superconductivity_2026}. The resulting ten-orbital tight-binding model contains seven Fermi pockets, including three bilayer-derived and four trilayer-derived pockets. The charge distribution reveals a charge transfer of approximately 0.1 electrons from the bilayer to the trilayer subsystem, leaving the bilayer hole-doped. The RPA analysis shows that the leading superconducting instability originates from the bilayer subsystem and possesses $s^{\pm}$ pairing symmetry, with the gap changing sign between the bilayer $\beta^{\rm II}$ and $\gamma^{\rm II}$ pockets. The trilayer subsystem acquires a nonzero superconducting gap through proximity to the bilayer subsystem, but does not possess a comparable intrinsic pairing gap amplitude. Our results suggest that the bilayer subsystem provides the dominant intrinsic pairing channel, while the trilayer subsystem enters the superconducting state through proximity effect.
Our work provides a useful framework for interpreting layer-dependent superconductivity in hybrid RP nickelates and suggests that proximity effect and self-doping may serve as complementary tuning methods for the pairing and phase coherence.

\begin{figure}[t]
\centering
\includegraphics[width=0.9\columnwidth]{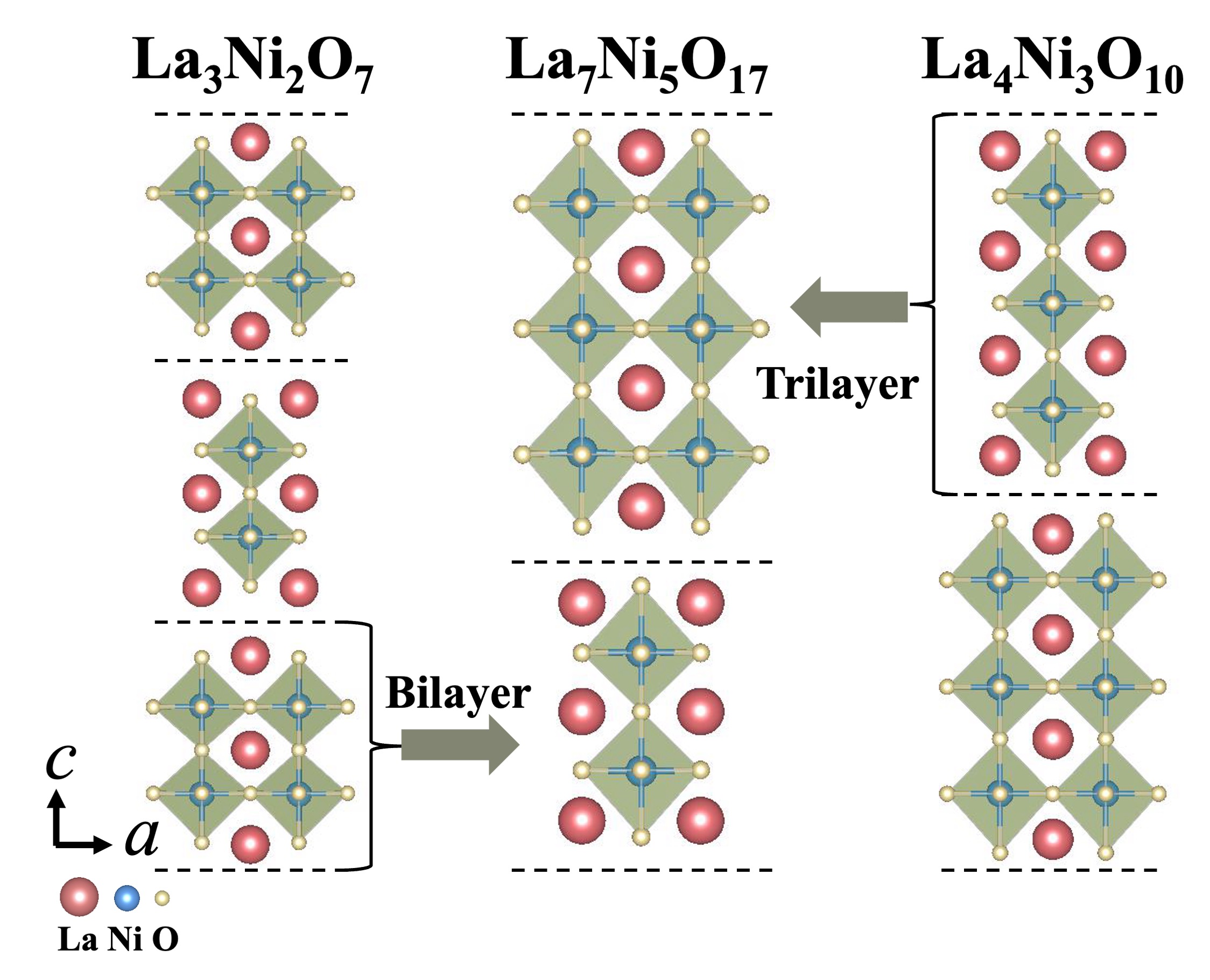}
\caption{Side view of crystal structures of the bilayer (La$_3$Ni$_2$O$_{7}$), trilayer (La$_4$Ni$_3$O$_{10}$) and bilayer-trilayer (La$_7$Ni$_5$O$_{17}$) RP phase nickelates. The red, blue, and yellow balls represent lanthanum, nickel, and oxygen atoms, respectively. }
\label{fig1}
\end{figure}

\section{Electronic properties}
\label{sec:electronic}

\begin{figure}[t]
\centering
\includegraphics[width=0.9\columnwidth]{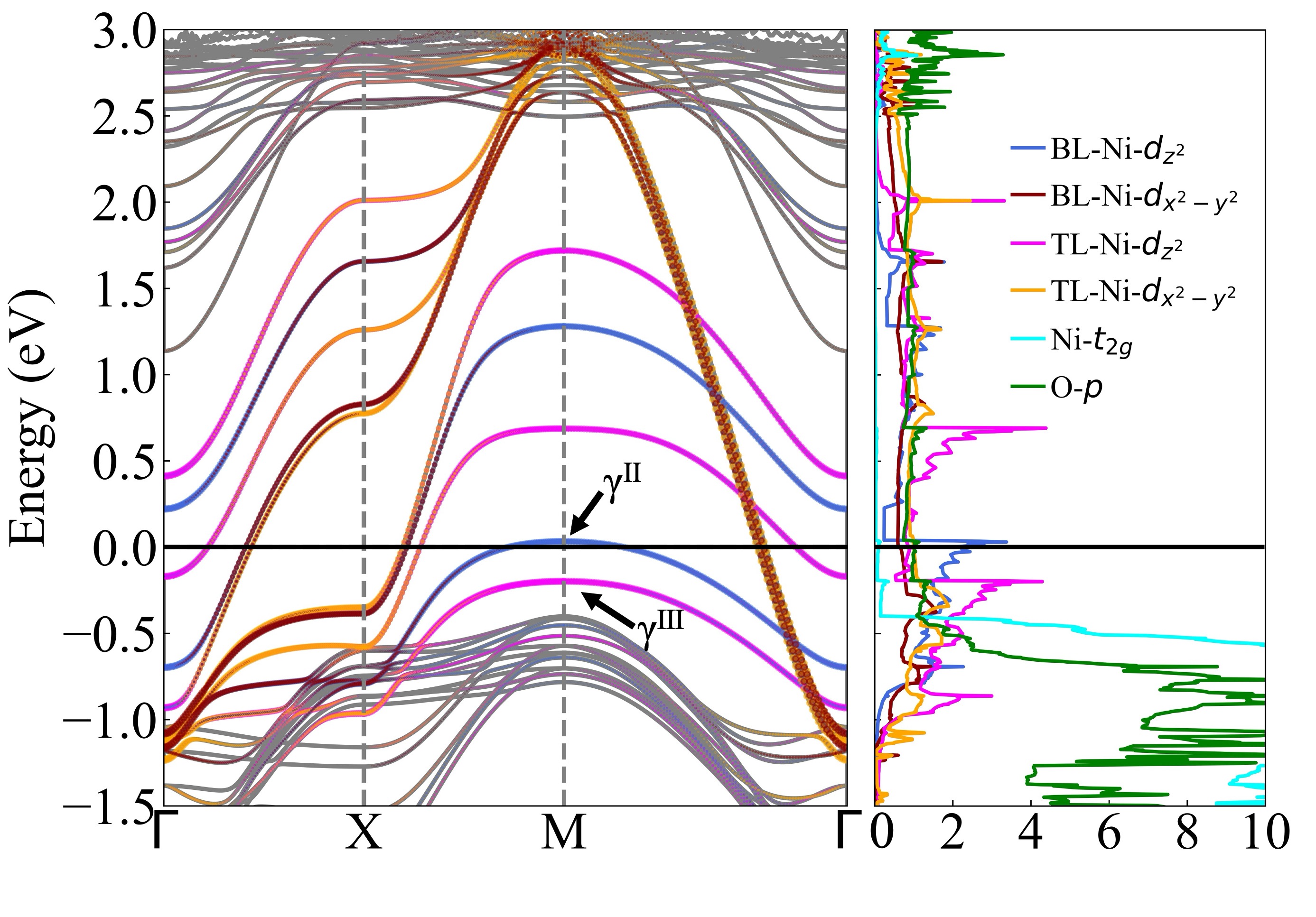}
\caption{DFT-calculated band structure and projected DOS of La$_7$Ni$_5$O$_{17}$. }
\label{fig2}
\end{figure}

The hybrid 2323 phase thin film La$_7$Ni$_5$O$_{17}$ consists of alternately stacked bilayer La$_3$Ni$_2$O$_7$ and trilayer La$_4$Ni$_3$O$_{10}$ subsystems. Adjacent subsystems are offset by an in-plane $(\frac{1}{2},\frac{1}{2})$ translation, a stacking feature characteristic of RP phases, as shown in Fig.\ref{fig1}. Under substrate constraint, thin-film La$_7$Ni$_5$O$_{17}$ is stabilized in a tetragonal phase. The substrate-induced in-plane compressive strain reduces the in-plane lattice parameters and elongates the lattice along the $c$ axis~\cite{nie_superconductivity_2026}. This behavior is similar to that of other thin-film RP nickelate superconductors~\cite{zhou_ambient-pressure_2025,ko_signatures_2025}.

DFT-calculated electronic band structure and projected density of states (DOS) are presented in Fig.~\ref{fig2}. The DFT calculation details are provided in Supplementary Materials~\cite{VASP1,VASP2,PAW1,PAW2,PhysRevLett.77.3865}. The bands near the Fermi level are mainly derived from Ni-$e_g$ orbitals, while the nearly fully occupied Ni-$t_{2g}$ bands lie below the Fermi level, similar to other RP nickelates. The electronic band structure of the 2323 phase near the Fermi level can be decomposed into two sets of subbands with predominantly bilayer and trilayer character, respectively. Around the M point, the bilayer-derived $\gamma^{\rm II}$ band crosses the Fermi energy and forms a $\gamma^{\rm II}$ pocket, whereas the trilayer-dominated $\gamma^{\rm III}$ band remains below the Fermi level. These features align with the ARPES observations~\cite{nie_superconductivity_2026}. Notably, the coexistence of bands from both subsystems around the Fermi level differs from that in other hybrid RP nickelates, such as the 1212 and 1313 phases, where the single-layer subsystem has a negligible contribution to the Fermi surface (FS)~\cite{Chen_2026,labollita2025correlated,PhysRevB.111.125111,PhysRevB.110.155145,PhysRevMaterials.8.074802}.

To gain more insight into the low-energy states of thin-film La$_7$Ni$_5$O$_{17}$, we perform Wannier downfolding on the Ni-$e_g$ orbitals. The basis contains the $d_{x^2-y^2}$ and $d_{z^2}$ orbitals on each of the five Ni sites in one unit cell, and the noninteracting Hamiltonian can be written as
\begin{align}
H_{{\rm TB}}
=\sum_{\bm r_i\Delta \bm r\mu\nu\sigma}t_{\Delta \bm r\mu\nu}
c^{\dagger}_{\bm r_i\mu\sigma}c_{(\bm r_i+\Delta \bm r)\nu\sigma}.
\label{eq1}
 \end{align}
Here $\bm r_i$ represents the coordinates of site $i$, $\Delta \bm r_{x}(\Delta \bm r_{y})\in [-1,1]$ represents the hopping up to the next-nearest neighbor. $\bm{r}_i$ denotes the unit cell index, while a finite $\Delta \bm{r}$ represents the interunit-cell separation. The indices $\mu, \nu=1, \cdots, 10$ contain the $d_{z^2}$ and $d_{x^2-y^2}$ orbitals of the upper and lower layers of the bilayer subsystem, as well as those of the trilayer subsystem. 

\begin{figure}[t]
\centering
\includegraphics[width=1\columnwidth]{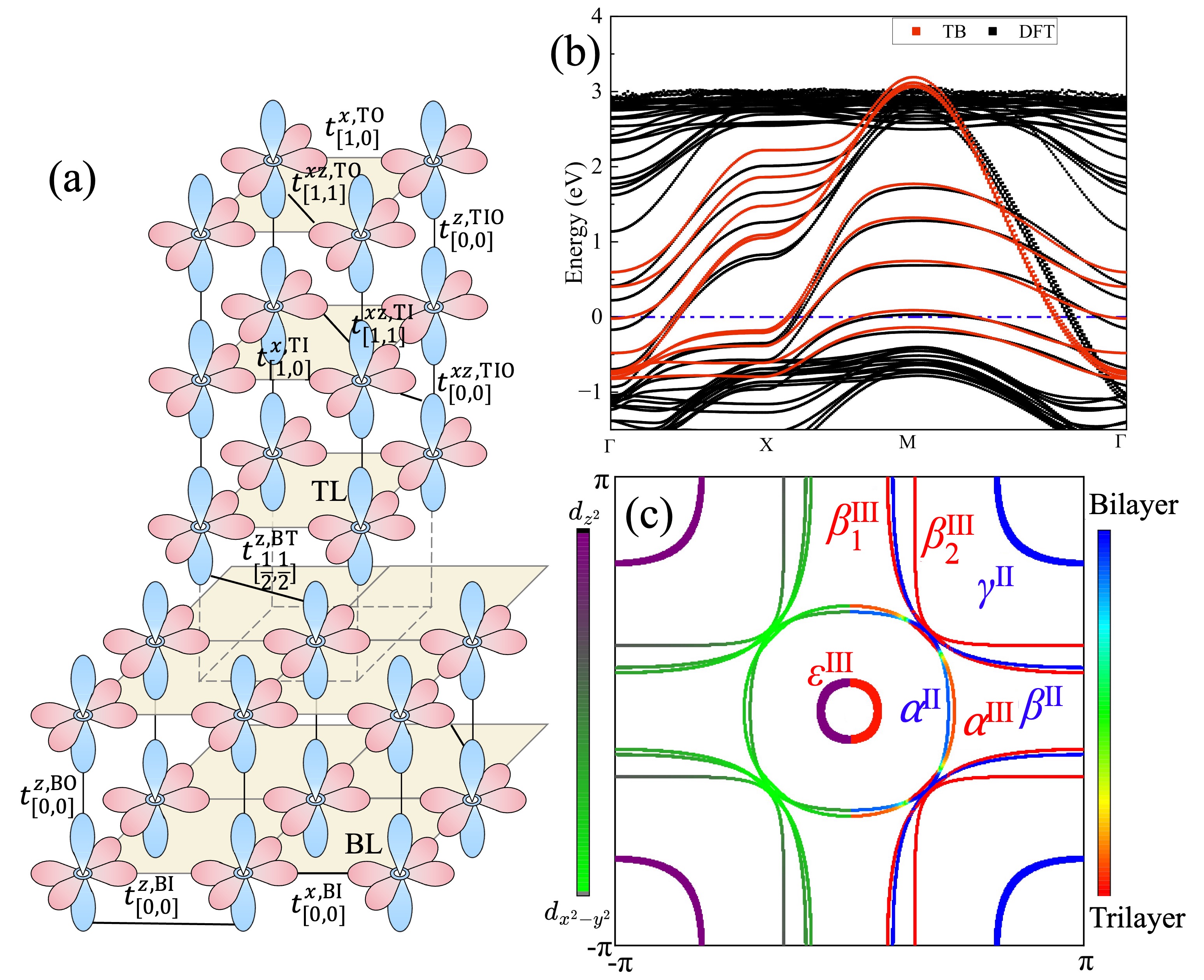}
\caption{ (a) Schematic of La$_7$Ni$_5$O$_{17}$ lattice of ten-orbital TB model. The dashed line denotes the $(\frac{1}{2},\frac{1}{2})$ translation of RP stacking between bilayer and trilayer sublattice. (b) Band structure of the TB model (red line), with the DFT band shown in the background. 
(c) FS in the BZ, with the seven pockets labeled. The color scheme on the left half represents the relative contributions of the $d_{z^2}$ and $d_{x^2-y^2}$ orbitals, while the color scheme on the right half indicates the relative contributions from Ni atoms in the bilayer and trilayer subsystems. }
\label{fig3}
\end{figure}

The experimentally realized La$_7$Ni$_5$O$_{17}$ thin film is approximately
8~nm thick, much thicker than the single-unit-cell slab used in
our calculation, and is therefore expected to contain a bulk-like
interior. By contrast, vacuum termination on both sides of our
single-unit-cell slab breaks the bulk mirror symmetry along the
$c$-axis and exaggerates the inequivalence between layers that are equivalent in the bulk. 
To construct an effective model for the bulk-like low-energy electronic structure of thin films, we symmetrized the Hamiltonian with respect to the mirror symmetry operator $M$ related to the bulk, $H_{sym}=\frac{1}{2}(H+MHM^\dagger)$, where $M$ permutes Wannier orbitals on bulk-mirror-related layers. This preserves the Wannier basis and Hermiticity while removing the termination-induced layer splitting in the finite-slab model. The ten-orbital lattice and the corresponding hopping paths are illustrated in Fig.~\ref{fig3}(a), with the hopping parameters listed in Table~\ref{tab:tb}. 

Figure~\ref{fig3}(b) shows the band structure of the ten-orbital model, which reproduces the DFT results, demonstrating that the ten-orbital model captures the low-energy electronic structure near the Fermi level. The calculated FS in Fig.~\ref{fig3}(c) comprises seven pockets. The $\alpha^{\rm II}$, $\beta^{\rm II}$, and $\gamma^{\rm II}$ pockets predominantly originate from the bilayer subsystem, whereas the $\alpha^{\rm III}$, $\beta_1^{\rm III}$, $\beta_2^{\rm III}$, and $\varepsilon^{\rm III}$ pockets originate from the trilayer subsystem. Notably, the $\gamma^{\rm II}$ band, which crosses the Fermi level, forms the $\gamma^{\rm II}$ pocket on the FS, whereas the $\gamma^{\rm III}$ band, which does not cross the Fermi level, fails to form one.
The $\gamma^{\rm II}$ and $\varepsilon$ pockets around the M and $\Gamma$ points are predominantly of $d_{z^2}$ orbital character, while the remaining pockets arise from hybridization of $d_{z^2}$ and $d_{x^2-y^2}$ orbitals. Since the thin-film La$_7$Ni$_5$O$_{17}$ is elongated along the $c$-axis, the interlayer hoppings are smaller than those of bulk La$_3$Ni$_2$O$_7$ and La$_4$Ni$_3$O$_{10}$, consistent with the behavior of thin-film La$_3$Ni$_2$O$_7$. The largest intersubsystem hopping between the bilayer and trilayer subsystems $t_{[\frac{1}{2},\frac{1}{2}]}^{z,\mathrm{BT}} =-0.012$ eV indicates the weak coupling between the two subsystems, similar to other hybrid RP nickelates. The ten-orbital model yields an intersubsystem charge transfer of approximately $0.1$ electrons per unit cell from the bilayer to the trilayer subsystem, leaving the bilayer subsystem effectively hole-doped. The small bilayer--trilayer hopping is also in line with weak hybridization between the two subsystems. 

\begin{table}[t]
\renewcommand{\arraystretch}{1.5}
\caption{Parameters of the TB model for 2323 phase La$_7$Ni$_5$O$_{17}$ in unit of eV. $x$ and $z$ denote the $d_{x^2-y^2}$ and $d_{z^2}$ orbitals, respectively. BI and BO are the intralayer and interlayer hoppings within the bilayer subsystem. TI and TO are the intralayer hoppings in the trilayer inner and outer layers, while TIO and TOO are the inner--outer and outer--outer interlayer hoppings in the trilayer subsystem. BT represents the bilayer--trilayer hopping. $\epsilon$ and $t$ denote on-site energies and hopping parameters, respectively.}
\noindent\begin{centering}
\begin{tabular*}{\columnwidth}{@{\extracolsep{\fill}}cccccccc@{}}
\hline\hline
$\epsilon_{z}^{\mathrm{B}}$ & $\epsilon_{x}^{\mathrm{B}}$ & $t_{[0,0]}^{z,\mathrm{BO}}$ & $t_{[0,1]}^{x,\mathrm{BI}}$ & $t_{[0,1]}^{z,\mathrm{BI}}$ & $t_{[0,1]}^{xz,\mathrm{BI}}$ & $t_{[0,1]}^{z,\mathrm{BO}}$ & $t_{[0,1]}^{xz,\mathrm{BO}}$ \\
0.362 & 0.859 & -0.564 & -0.481 & -0.098 & -0.223 & 0.019 & 0.030 \\ \hline
$t_{[1,1]}^{z,\mathrm{BI}}$ & $t_{[1,1]}^{x,\mathrm{BI}}$ & $\epsilon_{x}^{\mathrm{TO}}$ & $\epsilon_{z}^{\mathrm{TO}}$ & $\epsilon_{x}^{\mathrm{TI}}$ & $\epsilon_{z}^{\mathrm{TI}}$ & $t_{[0,1]}^{x,\mathrm{TI}}$ & $t_{[0,1]}^{x,\mathrm{TO}}$ \\
-0.018 & 0.072 & 0.936 & 0.822 & 0.557 & 0.353 & -0.488 & -0.485 \\ \hline
$t_{[0,1]}^{xz,\mathrm{TI}}$ & $t_{[0,1]}^{xz,\mathrm{TO}}$ & $t_{[0,1]}^{z,\mathrm{TI}}$ & $t_{[0,1]}^{z,\mathrm{TO}}$ & $t_{[1,1]}^{x,\mathrm{TO}}$ & $t_{[1,1]}^{x,\mathrm{TI}}$ & $t_{[1,1]}^{z,\mathrm{TI}}$ & $t_{[1,1]}^{z,\mathrm{TO}}$ \\
-0.249 & -0.232 & -0.110 & -0.104 & 0.072 & 0.067 & -0.021 & -0.019 \\ \hline
$t_{[0,1]}^{x,\mathrm{TIO}}$ & $t_{[0,1]}^{xz,\mathrm{TIO}}$ & $t_{[0,0]}^{z,\mathrm{TIO}}$ & $t_{[0,0]}^{z,\mathrm{TOO}}$ & $t_{[0,1]}^{z,\mathrm{TIO}}$ & $t_{[0,1]}^{z,\mathrm{TOO}}$ & $t_{[\frac{1}{2},\frac{1}{2}]}^{z,\mathrm{BT}}$ & \\
0.028 & 0.033 & -0.589 & -0.072 & 0.025 & -0.010 & -0.012 & \\
\hline\hline
\end{tabular*}
\label{tab:tb}
\par\end{centering}
\end{table}

\section{RPA study of the SC}
\label{sec:SC}

Starting from the TB Hamiltonian in Eq.~(\ref{eq1}), we introduce the extended multiorbital Hubbard interactions on each Ni site: intraorbital repulsion $U$, interorbital repulsion $V$, Hund's coupling $J_H$, and pair hopping $J'$. The relations $V=U-2J_H$ and $J'=J_H$ are required by the real-space rotational invariance of the Coulomb vertex. The bare susceptibility $\chi^{(0)}$ is evaluated using eigenvalues and eigenvectors of the full ten-orbital TB Hamiltonian. The RPA spin and charge susceptibilities are
\begin{equation}
\chi^{(s,c)}(\mathbf q,i\nu)=
\left[I\mp\chi^{(0)}(\mathbf q,i\nu)U^{(s,c)}\right]^{-1}
\chi^{(0)}(\mathbf q,i\nu),
\label{eq:rpa}
\end{equation}
where the upper and lower signs refer to spin and charge, respectively, and all quantities are matrices in the combined orbital--layer basis. Explicit interaction matrices are given in the Supplemental Material~\cite{takimoto2004strong,yada2005origin,kubo2007pairing,kuroki101unconventional,graser2009near}. There exists a critical interaction strength $U_c^{(c/s)}$, exceeding which $\chi^{(c/s)}$ diverges, leading to the charge/spin-density wave (CDW/SDW). Usually we have $U_c^{(c)}>U_c^{(s)}\equiv U_c$. For the present band structure at $U_c\approx 1.05$ eV.

\begin{figure}[t]
\centering
\includegraphics[width=1\columnwidth]{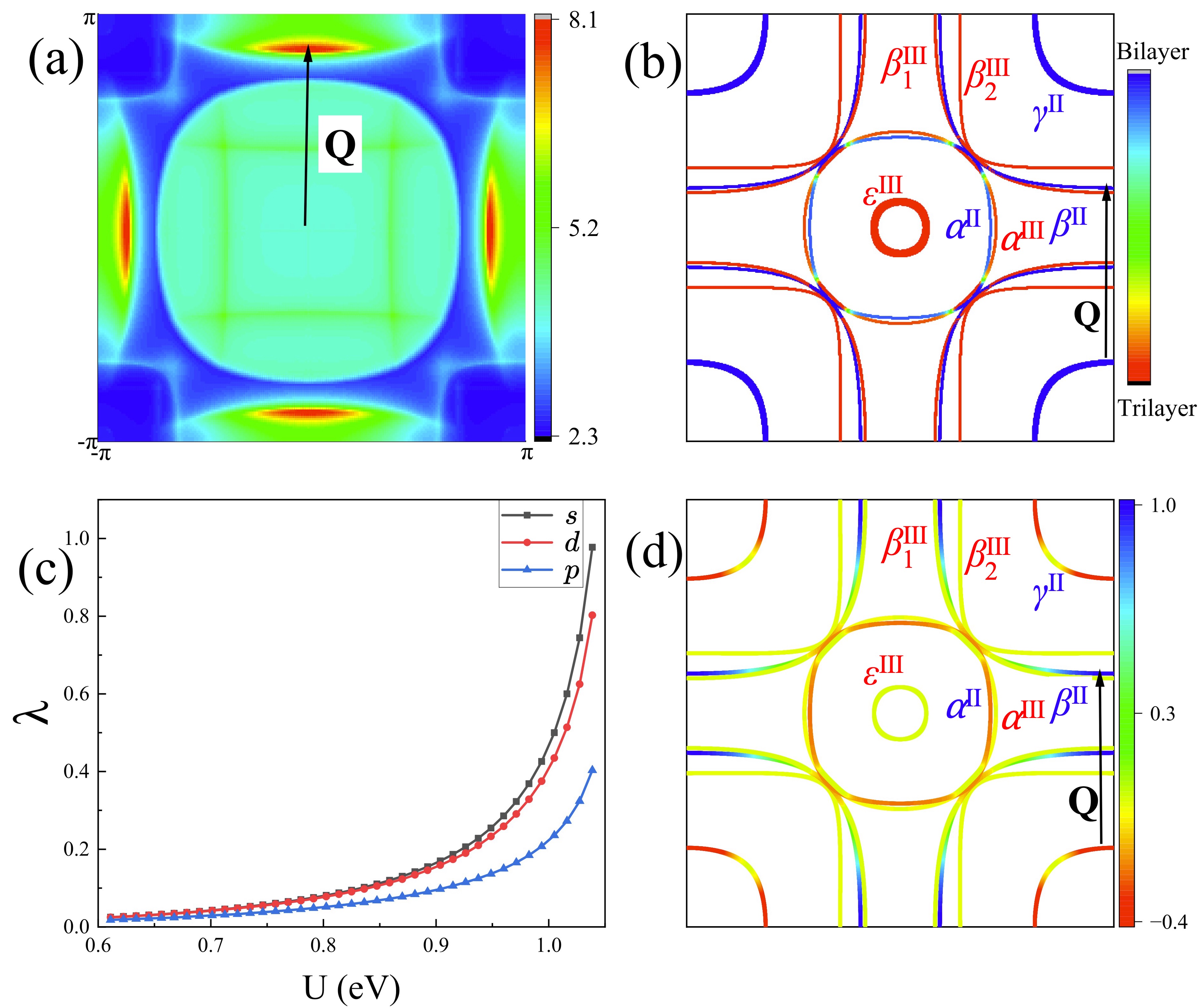}
\caption{(a) Distribution of the largest eigenvalue of the spin susceptibility matrix $\chi^{s}(q)$ in the BZ for $U=1$ eV and $J_H = U/6$. The susceptibility peaks at $\mathrm{Q}$. (b) The nesting wave vector $\mathrm{Q}$ connects the $\beta$ and $\gamma$ pockets of the bilayer subsystem. (c) The largest $\lambda$ of the various pairing symmetries as function of $U$ with fixed $J_H = U/6$. (d) The distributions of the leading $s^{\pm}$-wave pairing gap function in 2323 phase La$_7$Ni$_5$O$_{17}$.}
\label{fig4}
\end{figure}

The superconducting instability is determined from the linearized gap equation. Since the dominant contribution to the pairing interaction comes from momenta near the FS, we restrict the pairing to a thin shell around the FS, which gives
\begin{equation}
-\frac{1}{(2\pi)^2}\sum_{\beta}\oint_{\mathrm{FS}}
\frac{dq_{\parallel}}{v_F^{\beta}(\mathbf q)}
V^{\alpha\beta}(\mathbf k,\mathbf q)
\Delta_{\beta}(\mathbf q)
=\lambda\Delta_{\alpha}(\mathbf k),
\label{eq:gap}
\end{equation}
where $V^{\alpha\beta}$ contains both spin- and charge-fluctuation contributions. The largest eigenvalue $\lambda$ determines the leading pairing instability, with $T_c\propto\omega_{\rm D}e^{-1/\lambda}$ for a characteristic spin-fluctuation energy $\omega_{\rm D}$; the corresponding eigenvector gives the momentum-dependent gap structure. In the calculations below, we use $U=1.0$ eV and $J_H=U/6$.

Figure~\ref{fig4}(a) shows the largest eigenvalue of the RPA spin-susceptibility matrix in the $q_z=0$ plane. The distribution exhibits peaks at $\mathbf Q$ that correspond to the FS nesting vectors of the bilayer subsystem, as illustrated in Fig.~\ref{fig4}(b). Figure~\ref{fig4}(c) shows the dependence of the largest $\lambda$ on $U$ for different pairing symmetries, including the $s$-wave, $d$-wave, and $p$-wave. Consequently, the $s$-wave is the leading pairing symmetry and dominates the others. Figure~\ref{fig4}(d) shows the resulting pairing state, namely the gap distribution on the FS obtained from the linearized gap equation~\eqref{eq:gap} for the leading solution, i.e., the solution with the largest eigenvalue $\lambda$. The gap is concentrated on the bilayer pockets and changes sign between them, demonstrating an $s^{\pm}$-wave gap symmetry. This gap structure is consistent with the susceptibility enhancement. Comparing the peak positions with the FS identifies the dominant scattering as that connecting the bilayer $\beta^{\rm II}$ and $\gamma^{\rm II}$ pockets, precisely the pockets that carry the sign-reversed gap. Other portions of the FS, in particular the trilayer pockets, produce weaker enhancements and do not provide a comparably strong pairing channel at the interaction strength considered here.

\begin{figure}[t]
\centering
\includegraphics[width=1\columnwidth]{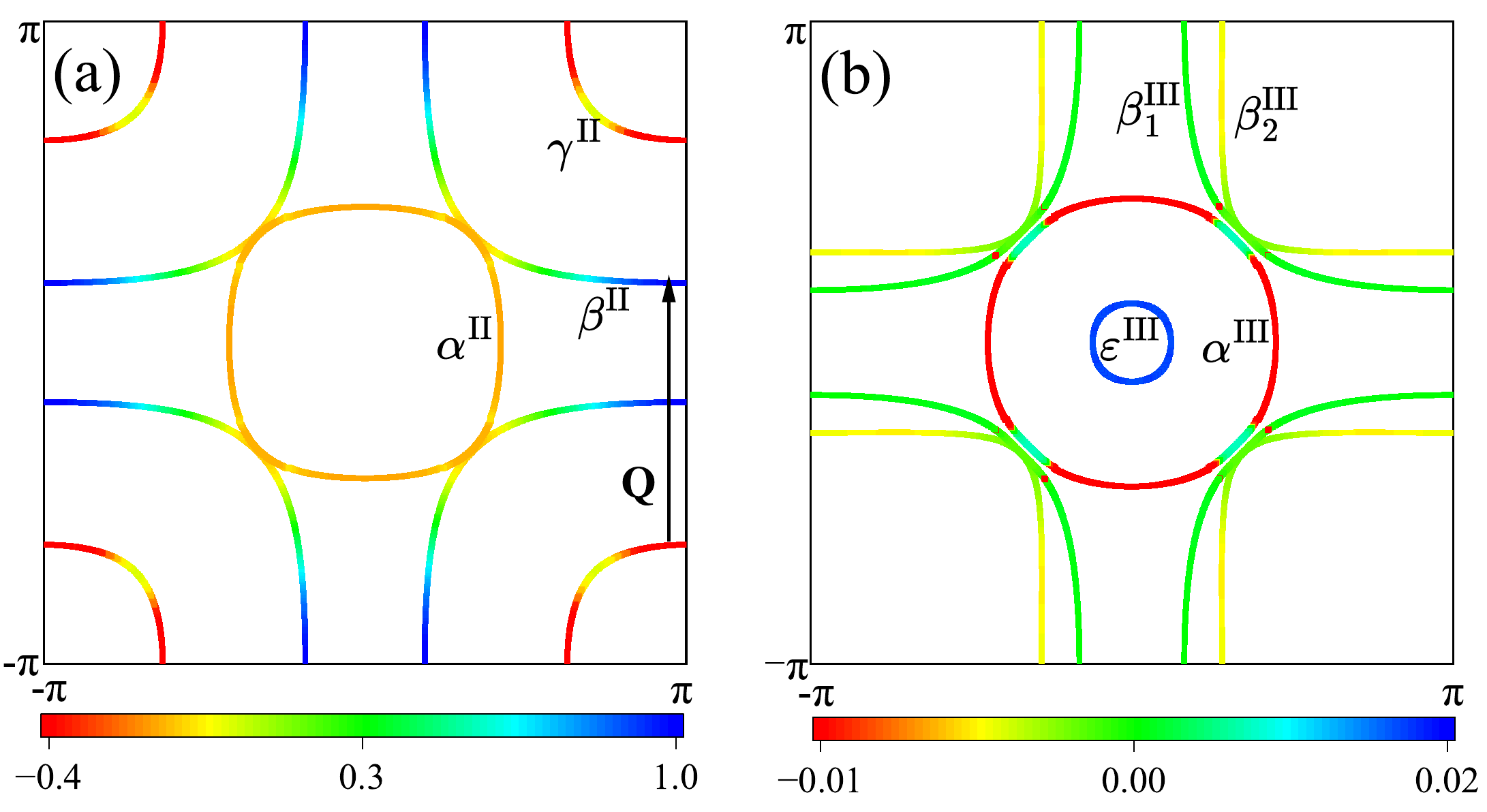}
\caption{(a) The distributions of the leading $s^{\pm}$-wave pairing gap function in bilayer subsystem. (b) The distributions of the leading $s^{\pm}$-wave pairing gap function in trilayer subsystem.}
\label{fig5}
\end{figure}

The weak response of the trilayer pockets raises the question of how the alternating 2323 stacking develops long-range superconducting order. To address this question and the role of the trilayer subsystem in the superconducting state, we plot the leading gap function of Fig.~\ref{fig4}(b) separately on the FS sheets of the bilayer and trilayer subsystems in Fig.~\ref{fig5}(a) and \ref{fig5}(b), respectively. As shown in Fig.~\ref{fig5}(b), the gap on the trilayer pockets exhibits the same $s^{\pm}$-wave sign structure as that on the bilayer pockets, but with an amplitude smaller by roughly two orders of magnitude. Such weak pairing indicates that the trilayer subsystem alone can hardly sustain intrinsic superconductivity at the relevant temperature scale. The intrinsic pairing tendency of the isolated trilayer subsystem is further examined in Appendix~\ref{app:TL}. The $s^{\pm}$ gap on the trilayer FS in the 2323 compound is thus proximity-induced by the adjacent bilayer subsystem, where pairing is strong. In this picture, the bilayer subsystem provides the origin of pairing, and the intersubsystem proximity coupling imposes the same sign-changing pairing symmetry on the trilayer layers, establishing long-range phase coherence across the entire stack.

\begin{figure}[t]
\centering
\includegraphics[width=0.7\columnwidth]{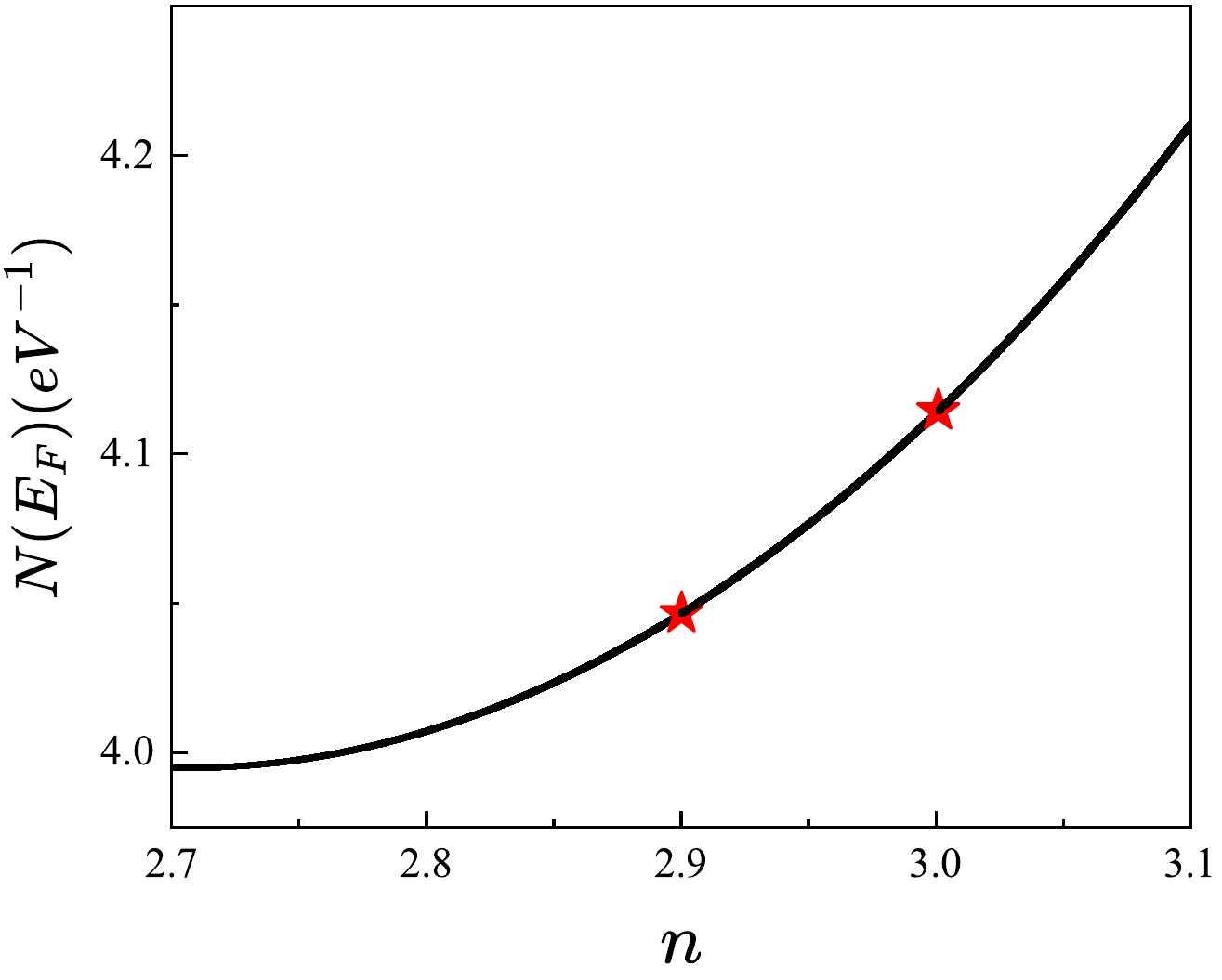}
\caption{Fermi-level density of states $N(E_F)$ as a function of electron filling $n_e$ for La$_3$Ni$_2$O$_7$. Calculations use a 16000$\times$16000 momentum mesh.}
\label{fig8}
\end{figure}

Since the SC of the 2323 phase is dominated by the bilayer subsystem, the reduced $T_c$ of thin-film La$_7$Ni$_5$O$_{17}$ relative to La$_3$Ni$_2$O$_7$ thin films~\cite{nie_superconductivity_2026,ko_signatures_2025,zhou_ambient-pressure_2025} can be understood directly at the level of the bilayer subsystem. Compared with bulk La$_3$Ni$_2$O$_7$, the bilayer subsystem in the 2323 phase is hole-doped by intersubsystem charge transfer. This hole doping enlarges the separation between the top of the bilayer $\gamma^{\rm II}$ band and the Fermi level. Figure~\ref{fig8} shows the filling dependence of the Fermi-level DOS for La$_3$Ni$_2$O$_7$. Hole doping from $n_e=3$ to $n_e=2.9$ reduces the DOS by approximately $1.6\%$. Since the pairing eigenvalue $\lambda$ scales with this DOS, the bilayer pairing strength, and hence $T_c$, is correspondingly reduced.

\section{Conclusion}
\label{sec:conclusion}

In summary, we have studied the electronic structure and superconducting pairing mechanism of thin-film La$_7$Ni$_5$O$_{17}$ using DFT and RPA. The calculated electronic structure can be separated into two sets of weakly coupled sub-bands that originate predominantly from the bilayer and trilayer subsystems. In particular, the bilayer-derived $\gamma^{\rm II}$ band crosses the Fermi energy, whereas the corresponding trilayer-derived $\gamma^{\rm III}$ band remains below it, consistent with ARPES measurements~\cite{nie_superconductivity_2026}. The resulting FS contains seven pockets, three predominantly bilayer-dominated and four predominantly trilayer-derived. The ten-orbital TB model reveals an intersubsystem charge transfer of $\sim$ 0.1 electrons per unit cell from the bilayer to the trilayer subsystem. This self-doping leaves the bilayer subsystem hole-doped and modifies the position of its $\gamma^{\rm II}$ band relative to the Fermi energy. 

The RPA calculation shows that the leading pairing instability is concentrated in the bilayer subsystem and has sign-changing $s^{\pm}$ pairing symmetry, with opposite gap signs on the bilayer $\beta^{\rm II}$ and $\gamma^{\rm II}$ pockets. The trilayer subsystem acquires a finite superconducting gap through proximity effect, but does not exhibit a comparable intrinsic pairing gap amplitude. Thus, the bilayer subsystem provides the dominant pairing channel, whereas the trilayer subsystem modifies the pairing problem through intersubsystem charge redistribution and acquires a weaker proximity-induced superconducting pairing.

These results demonstrate that the SC of the 2323 phase cannot be understood by simply superposing the electronic structures of the bilayer La$_3$Ni$_2$O$_{7}$ and trilayer La$_4$Ni$_3$O$_{10}$. Intersubsystem charge transfer
changes the electron filling of the bilayer subsystem and thereby the position of the $\gamma^{\rm II}$ band, while the residual bilayer--trilayer coupling transfers a weaker component of the leading pairing eigenfunction to the trilayer subsystem. More generally, La$_7$Ni$_5$O$_{17}$ realizes a selectively coupled multilayer superconductor in which the subsystem responsible for intrinsic pairing is distinct from the subsystem that acquires an induced superconducting gap. This separation provides a useful framework for understanding layer-dependent SC in hybrid RP nickelates and suggests that self-doping and intersubsystem coupling can be employed as complementary means of tuning pairing and superconducting coherence.

\begin{acknowledgements}
This work is supported by National Natural Science Foundation of China (Grant Nos. 92565303, 12494591, 12574141, 12234016 and 12604205), National Key Research and Development Program of China (2022YFA1402802), CAS Superconducting Research Project (SCZX-0101), Zhejiang Provincial Natural  Science Foundation of China (ZCLQN25A0402), Guangdong Provincial Key Laboratory of Magnetoelectric Physics and Devices (2026B1212170049), Research Center for Magnetoelectric Physics of Guangdong Province (2024B0303390001), and Guangdong Provincial Quantum Science Strategic Initiative (Nos. GDZX2401010 and
GDZX2601002).

\end{acknowledgements}

\appendix
\section{Intrinsic pairing tendency of the trilayer subsystem}
\label{app:TL}

In the main text, we have shown that the leading pairing instability of the 2323 phase is dominated by the bilayer subsystem, while the trilayer subsystem acquires its gap through the proximity effect. Here we examine the intrinsic pairing tendency of the trilayer subsystem itself. To this end, we switch off the bilayer--trilayer hopping and perform the RPA calculation restricted to the trilayer sector, i.e., the bare and RPA susceptibilities, the pairing vertex, and the linearized gap equation~\eqref{eq:gap} are evaluated using only the $e_g$ orbitals of the three trilayer Ni layers and the four trilayer-derived FS sheets.

\begin{figure}[t]
\centering
\includegraphics[width=1\columnwidth]{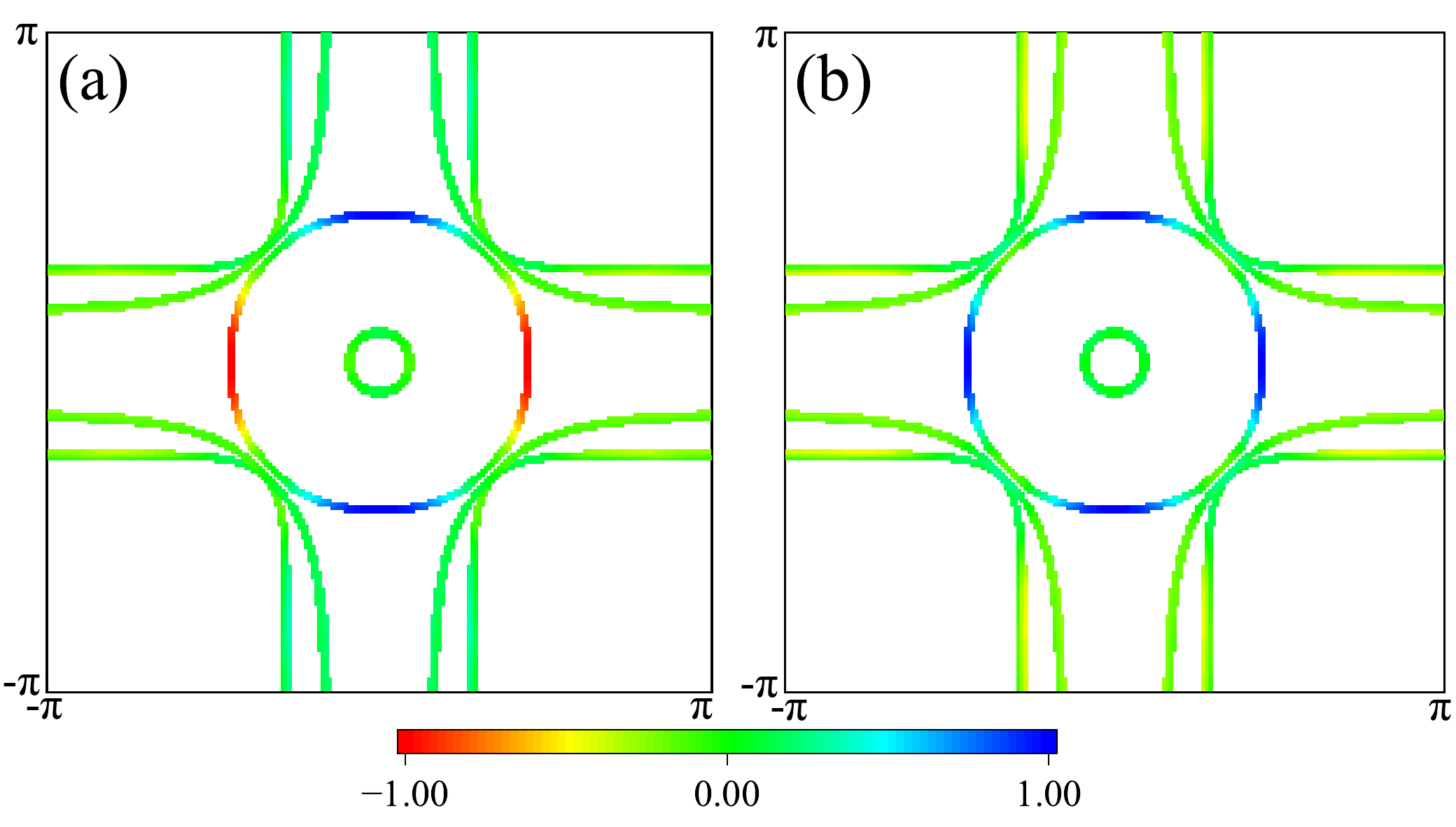}
\caption{(a) Distribution of the leading $d$-wave pairing gap function on the Fermi-surface sheets of the trilayer subsystem. (b) Same as (a) but for the $s$-wave solution.}
\label{fig6}
\end{figure}

\begin{figure}[t]
\centering
\includegraphics[width=0.7\columnwidth]{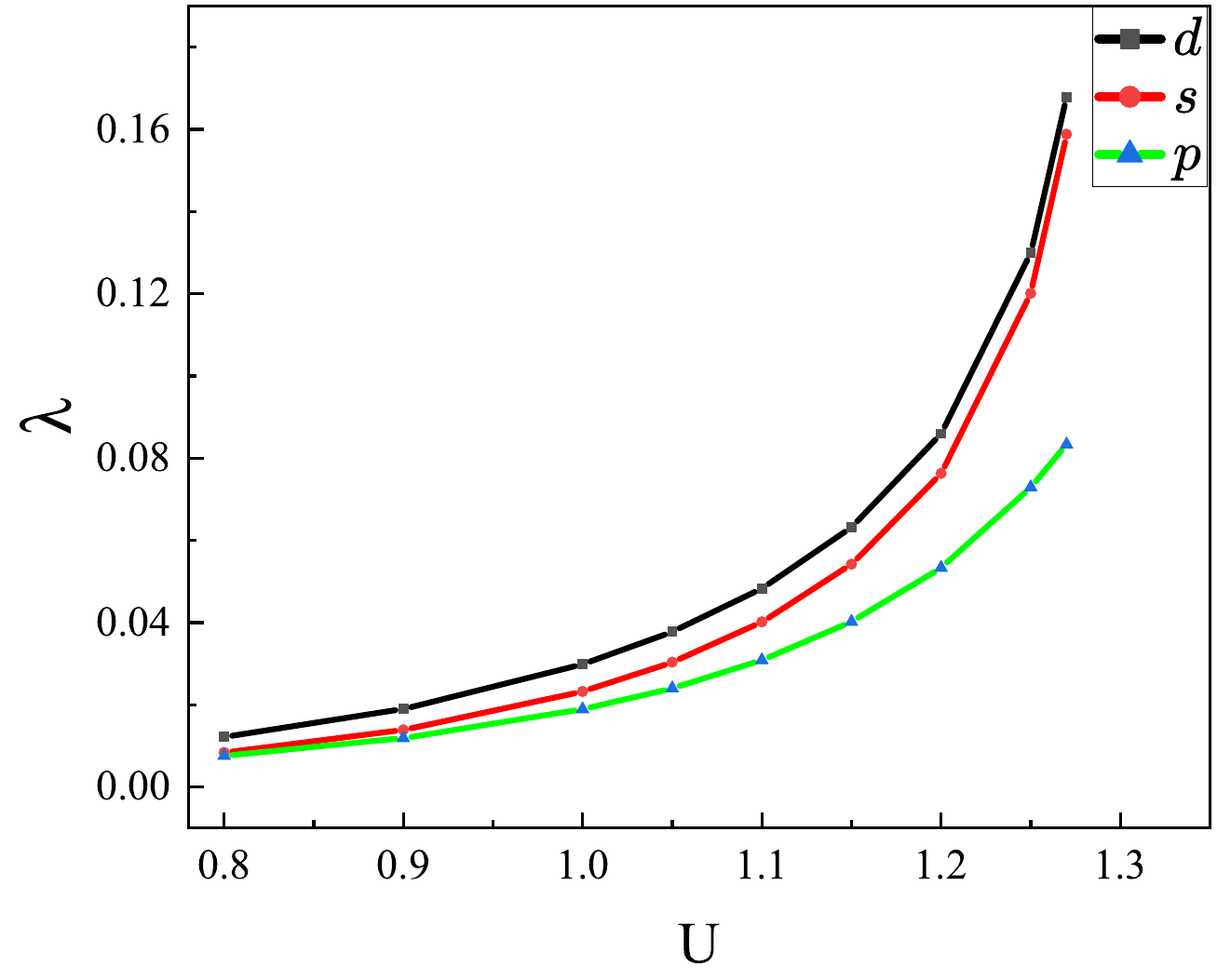}
\caption{ Pairing eigenvalues $\lambda$ as functions of the interaction strength $U$, showing that the competition between the $d$-wave and $s$-wave channels is progressively enhanced as $U$ approaches the critical strength $U_c$ of the trilayer subsystem.  }
\label{fig7}
\end{figure}

The two leading pairing solutions obtained at $U=1.0$ eV and $J_H=U/6$ are displayed in Figs.~\ref{fig6}(a) and \ref{fig6}(b). They correspond to $d$-wave and $s$-wave pairing states, respectively. The competition between these two channels is illustrated in Fig.~\ref{fig7}, which shows the evolution of their eigenvalues $\lambda$ with $U$. Throughout the studied range, the two eigenvalues are comparable, and both  increase with $U$, but the $s$-wave eigenvalue grows more rapidly near $U_c$. Nevertheless, at the interaction strength adopted in the main text, the largest trilayer eigenvalue remains much smaller than the leading eigenvalue of the bilayer subsystem. This confirms that the trilayer subsystem alone does not develop a comparable pairing instability, and that its superconducting gap in the 2323 phase is proximity-induced by the adjacent bilayer subsystem.

\bibliography{references}
\end{document}